\documentclass{article}
\usepackage[T1]{fontenc}
\usepackage{iclr2027_conference,times}
\usepackage{amsmath,amssymb,graphicx,booktabs,multirow}
\usepackage{hyperref}
\usepackage{xurl}
\usepackage{microtype}
\newcommand{\PMA}{\textsc{PMA}}
\newcommand{\Ord}{\textsc{Ordinary}}
\newcommand{\STIP}{\textsc{STIP-Attn}}
\newcommand{\Aloe}{\textsc{AloePri-Attn}}
\newcommand{\headDim}{d_h}
\newcommand{\vech}{\operatorname{vech}}
\newcommand{\cosdist}{d_{\mathrm{cos}}}
\hypersetup{pdfauthor={Wenzhuo Zheng, Zhengyi Li, Ziyu Xiao, Yangjie Zhou, Fan Zhang, Yuxuan Jiang, Minyi Guo, Jingwen Leng, Ning Liu},pdftitle={Partition-and-Merge Attention: Sequence-Axis Obfuscation for Private LLM Inference}}
\begin{document}

\title{\raggedright Partition-and-Merge Attention: Sequence-\\
Axis Obfuscation for Private LLM Inference}
\iclrfinalcopy
\author{Wenzhuo Zheng$^{1}$\thanks{Equal contribution.}\kern.5em,\quad Zhengyi Li$^{1}$\footnotemark[1]\kern.5em,\quad Ziyu Xiao$^{1}$,\quad Yangjie Zhou$^{2}$\thanks{Corresponding authors: Yangjie Zhou (\href{mailto:yj_zhou@nus.edu.sg}{yj\_zhou@nus.edu.sg}) and Ning Liu (\href{mailto:ningliu@sjtu.edu.cn}{ningliu@sjtu.edu.cn}).}\kern.5em,\quad Fan Zhang$^{1}$,\\
\textbf{Yuxuan Jiang$^{1}$,\quad Minyi Guo$^{1}$,\quad Jingwen Leng$^{1,3,4}$,\quad Ning Liu$^{1}$}\footnotemark[2]\\[3pt]
$^{1}$\,Shanghai Jiao Tong University \qquad $^{2}$\,National University of Singapore\\
$^{3}$\,Shanghai Qizhi Institute \qquad $^{4}$\,TokMach}

\maketitle

\begin{abstract}
Large language models are widely deployed as cloud services, making the protection of users' sensitive inputs increasingly important. Cryptographic methods provide strong privacy guarantees, but their high cost limits their practicality for large-scale LLM inference. Obfuscation-based methods retain efficient inference but largely focus on feature transformations, leaving the sequence dimension unprotected. We introduce Partition-and-Merge Attention (PMA), which adds sequence-axis obfuscation to feature-transformed inference. During prefill, a Trusted Client computes attention within the current block, while the Server computes attention over key/value rows permuted within preceding blocks. During decode, the Client accumulates newly generated key/value rows and permutes each completed window before uploading it to the Server cache. Exact merging preserves ordinary attention in real arithmetic while keeping historical attention on the Server. Experiments on Qwen1.5-MoE-A2.7B show reduced ordered prompt reconstruction under the evaluated prefill attack. Under the evaluated completed-window reconstruction attack, PMA reduces ROUGE-L F1 from 0.9813--1.0000 for attention-path adaptations of STIP and AloePri to 0.2419, while maintaining WikiText-2 perplexity close to ordinary inference. PMA adds sequence-axis obfuscation while retaining the asymptotic attention complexity of feature-based obfuscation.
\end{abstract}

\section{Introduction}
\label{sec:introduction}

Protecting users' sensitive inputs is essential for deploying large language models (LLMs) as cloud services. The service provider processes users' requests and may infer private text from the information available during inference~\citep{zheng2024permllm,luo2025centaur}. Homomorphic encryption and secure multiparty computation provide strong privacy guarantees, but their computation and communication costs can make interactive generation expensive~\citep{hao2022iron,pang2024bolt}. For example, NEXUS reports 51.84\,s amortized latency per input to generate one output token with Llama-3-8B on four A100 GPUs~\citep{zhang2025nexus}.\footnote{Reported with eight-token inputs and a batch size of 32.} Obfuscation-based methods offer a more efficient route by transforming feature representations and adapting model parameters to operate on them. Systems such as STIP and AloePri report inference efficiency close to their unprotected baselines~\citep{yuan2026stip,lin2026aloepri}, motivating further protection along this route.

Feature obfuscation, however, leaves a separate source of input leakage: the sequence dimension. Changing the feature coordinates of a representation does not hide which token position it represents. During prefill, the pattern of permitted attention connections can reveal token order; during decode, the order in which cached representations arrive provides a second signal. These observations expose \emph{sequence correspondence}, the mapping between visible representations and logical token positions, helping an attacker align observations with candidate text. Simply shuffling representations is insufficient if the computation reveals their original order. STIP already notes this difficulty for causal masking~\citep{yuan2026stip}; here, we analyze the sequence-correspondence problem across both prefill and decode. Keeping all attention on a trusted client avoids these direct signals, but makes its workload grow with the context. Effective sequence protection must therefore retain cloud computation over the growing history.

We propose \emph{Partition-and-Merge Attention} (PMA) to extend feature obfuscation with protection for sequence correspondence in a Trusted Client--Server setting. PMA assigns the order-revealing attention within a small group of tokens to the Client, while the Server computes attention over earlier groups whose rows have been independently shuffled. Newly generated representations are likewise collected into small windows and shuffled before upload. The Client exactly combines the two parties' partial results, preserving ordinary attention in real arithmetic. This design obscures token order within each block or window while keeping attention over the growing history on the Server. The Client's attention work per query depends on the block or window size, rather than the full context length.

Our contributions are:
\begin{enumerate}
    \item We identify and analyze sequence correspondence leakage in obfuscated LLM inference, showing how token order remains exposed during both prefill and decode despite feature protection.
    \item We propose PMA to protect against sequence-correspondence leakage in feature-obfuscated inference while preserving attention correctness and efficient cloud computation.
    \item We evaluate reconstruction, language-model quality, and execution cost. On Qwen1.5-MoE-A2.7B, PMA lowers reconstruction under the evaluated attacks and retains perplexity close to ordinary inference. It also reduces request latency relative to Trusted-Client Full Attention in our same-host CPU--GPU simulation.
\end{enumerate}

\section{Background and Related Work}
\label{sec:related-work}

\subsection{LLM Inference}

Decoder-only Transformer LLMs map tokens to embeddings, process them through stacked layers, and project the final representations to next-token logits~\citep{vaswani2017attention,qwen2024qwen25}. Each layer combines self-attention, a feed-forward network, normalization, and residual connections. Attention mixes information across token positions; the feed-forward network transforms each token's features. In mixture-of-experts (MoE) models, a router selects feed-forward experts for each token, sometimes alongside shared experts~\citep{qwen2024moe}.

Autoregressive inference has two stages. \emph{Prefill} processes the prompt positions in parallel and computes the distribution for the first output token. Each layer stores its keys and values in a \emph{K/V cache}. \emph{Decode} then processes one new token per step, reusing historical K/V vectors and appending the current pair instead of recomputing the history.

Self-attention uses queries $Q$, keys $K$, and values $V$, obtained by learned projections of token representations. For one head, scaled dot-product attention is~\citep{vaswani2017attention}
\[
\operatorname{Attn}(Q,K,V;M)
=\operatorname{softmax}_{\rm row}\!\left(\frac{QK^\top}{\sqrt{d_h}}+M\right)V,
\qquad
M_{ij}=\begin{cases}0,&j\leq i,\\-\infty,&j>i,\end{cases}
\]
where $d_h$ is the head dimension and $i,j$ are logical query and key positions. The \emph{causal mask} $M$ is added to the query--key scores before softmax, assigning zero attention weight to future positions. In prefill, its permitted entries form a lower triangle. In single-token decode, the cache contains only past and current positions, so all available keys are permitted. Models using rotary positional embeddings (RoPE) rotate Q/K according to their logical positions before computing these scores~\citep{su2024roformer}. In a token-representation matrix, rows index token positions and columns index feature coordinates; these are the sequence and feature axes of obfuscation.

\subsection{Related Work}

\paragraph{Cryptographic private inference.}
Cryptographic protocols protect Transformer inference through homomorphic encryption, secure multiparty computation, or combinations of the two~\citep{chen2022thex,hao2022iron,li2023mpcformer,pang2024bolt,zhang2025nexus,xu2025breaking}. Their efficiency improvements target linear and nonlinear operators, communication, and conversion between cryptographic representations~\citep{hao2022iron,pang2024bolt,xu2025breaking,zeng2026pcformer}. Repeating protected computation during token generation makes these costs especially important for autoregressive LLMs.

\paragraph{Obfuscation-based and hybrid private inference.}
Obfuscation-based and hybrid methods reduce inference cost by using permutations or other feature transformations to protect model parameters or intermediate representations~\citep{zheng2024permllm,yuan2026stip,luo2025centaur,lin2026aloepri}. STIP uses semi-symmetric permutations in three-party inference; AloePri jointly transforms inputs and model parameters. STIP also explains why a permuted causal mask reveals the sequence permutation~\citep{yuan2026stip}. PMA builds on feature obfuscation by protecting within-block and within-window sequence correspondence during attention computation.

\paragraph{Reconstruction from intermediate representations.}
Intermediate model representations can reveal private information even when the original text is not directly exposed. Hidden-state observations support prompt reconstruction~\citep{thomas2025hidden}, K/V-cache contents support sensitive-input recovery~\citep{luo2026shadow}, and differently shuffled activations can be aligned for model extraction~\citep{li2026shuffling}. Thomas et al.\ also introduce Cascade, which distributes sequence shards across multiple parties. PMA instead combines the attention results of one Trusted Client and one Server, adding sequence protection within a two-party architecture.

\section{Sequence Correspondence Exposure under Feature Transformations}
\label{sec:exposure}

Feature transformations can obscure feature coordinates while leaving
row-to-position associations visible. We consider two-party inference between
a Trusted Client and a semi-honest Server that holds the model, follows the
prescribed protocol, and records the information available during normal
execution. This information includes transformed attention representations, the
query--key pairs admitted by masked attention, and the order of K/V-cache
updates. The Server can retain and analyze its complete execution transcript, including returned merged attention outputs. The Trusted Client holds the input, logical token
positions, and request-specific sequence permutations.

We define \emph{sequence correspondence} as the association between logical
token positions and the sequence-indexed objects observed by the Server. In prefill, logical positions index query rows and paired K/V rows, which in
turn index the rows and columns of the attention-score map. Permuting the query and K/V rows changes their physical
order and reorders the attention rows and columns accordingly, while
preserving these associations. In decode, cache insertion order directly
associates each new K/V row with its generation step.

\subsection{Causal Masking Reveals Logical Order in Prefill}
\label{sec:prefill-exposure}

For a causal block of $B$ valid tokens, let $C$ be the binary attention support: $C_{ij}=1$ when the causal mask permits query $i$ to attend to key $j$ ($M_{ij}=0$), and $C_{ij}=0$ otherwise. Its row counts are $(1,\ldots,B)$ and its column counts are $(B,\ldots,1)$. For query-row permutation $\Pi$ and shared K/V-row permutation $\Sigma$, the observed support is $\widetilde C=\Pi C\Sigma^\top$, with $\mathbf1$ denoting the all-ones vector:
\begin{equation}
\widetilde C\mathbf1=\Pi C\mathbf1,\qquad
\widetilde C^\top\mathbf1=\Sigma C^\top\mathbf1.
\label{eq:permuted-support-counts}
\end{equation}
The counts remain distinct: sorting rows by increasing count restores query order, and sorting columns by decreasing count restores the shared K/V order. The Server only needs to determine the allowed query--key pairs; the mask need not be materialized. The same argument applies to a shorter final block using its valid length. Appendix~\ref{sec:correctness-details} gives the details.

\subsection{K/V-Cache Updates Reveal Logical Order in Decode}
\label{sec:decode-exposure}

Autoregressive decode produces one new K/V pair at each generation step. If
each pair is immediately added to the Server cache, cache insertion order is
generation order. Buffering several rows only delays their visibility; if
they are later added in the same order, their relative order remains exposed.
Feature transformations do not alter this insertion order. The buffered rows
must therefore be permuted before cache insertion.

The attacks in
Section~\ref{sec:evaluation}
combine this ordering information with candidate-token or K/V-state matching. These observations
lead to two design choices: the Trusted Client computes masked current-block
attention in prefill, and each completed K/V window is permuted before it is
appended to the Server cache in decode.

\begin{figure*}[t]
\centering
\includegraphics[width=\textwidth]{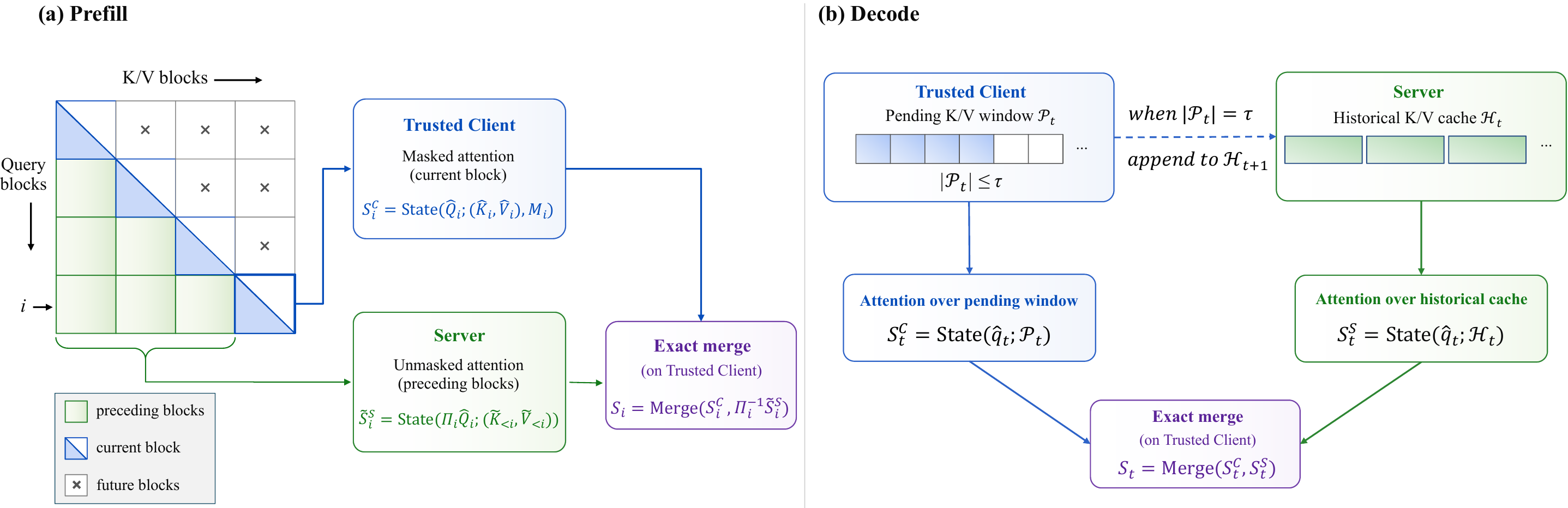}
\caption{Overview of PMA. In prefill, the Trusted Client computes masked
attention within the current block, while the Server computes unmasked
attention over preceding K/V blocks using row-permuted queries and K/V.
The Client restores the Server state to logical query order and merges the
two partial states. In decode, the Client attends to the pending K/V window,
while the Server attends to the historical cache. Completed prompt blocks
and decode windows are row-permuted before their K/V rows are stored by the
Server. Both decode branches use the current query $\widehat q_t$; only the
K/V paths are shown.}
\label{fig:method}
\end{figure*}

\section{Partition-and-Merge Attention}
\label{sec:method}

PMA partitions attention between a Trusted Client and a Server, then exactly merges their partial softmax states (Figure~\ref{fig:method}). The Client handles masked current-block attention in prefill and a pending K/V window in decode; the Server handles unmasked historical attention. Fresh row permutations obfuscate stored row order within each block/window, while block/window order remains visible.

PMA focuses on protecting sequence correspondence in attention and the K/V cache. For the remaining modules, PMA can be combined with existing feature-obfuscation schemes and complementary sequence-axis obfuscation, as discussed in Section~\ref{sec:composition}. In the default attention-scope prototype, the Server sends normalized hidden states in the Ordinary feature basis to the Client. The Client uses its provisioned projection weights to form Q/K/V, applies RoPE to Q/K and the compatible feature transforms, and supplies the transformed queries and permuted K/V blocks described below.

\subsection{Compatible Feature and Row Transformations}
\label{sec:transformations}

Using the attention definition in Section~\ref{sec:related-work}, let $Q\in\mathbb R^{n_q\times d_h}$ and $K,V\in\mathbb R^{n_k\times d_h}$ for one head, where $n_q,n_k$ count query and K/V rows and $d_h$ is the head dimension. The additive mask $M$ has shape $n_q\times n_k$. We omit $M$ for unmasked attention. Let $Q^{\rm R},K^{\rm R}$ denote post-RoPE queries and keys. For invertible feature transforms $G,H\in\mathbb R^{d_h\times d_h}$, define
\begin{equation}
\widehat Q=Q^{\rm R}G,\quad \widehat K=K^{\rm R}G^{-\top},\quad
\widehat V=VH,\quad \widehat W_O=H^{-1}W_O.
\label{eq:feature-transformations}
\end{equation}
Our implementation uses signed feature permutations. The paired query/key transforms preserve logits:
\begin{equation}
\widehat Q\widehat K^\top=Q^{\rm R}(K^{\rm R})^\top.
\label{eq:qk-compatibility}
\end{equation}
The value transform passes through the unchanged attention weights and is removed by the output projection:
\begin{equation}
\operatorname{Attn}(\widehat Q,\widehat K,\widehat V;M)\widehat W_O
=\operatorname{Attn}(Q^{\rm R},K^{\rm R},V;M)W_O.
\label{eq:value-output-compatibility}
\end{equation}
Here $W_O\in\mathbb R^{d_h\times d_{\rm model}}$ is the current query head's output-projection block, with model width $d_{\rm model}$. In grouped-query attention (GQA), multiple query heads share one K/V head and therefore share its feature transforms $G,H$. Any downstream feature-basis change can also be folded into this projection.

The Trusted Client applies RoPE using logical positions before the feature
and row transformations. Applying RoPE according to the permuted row indices
would change the attention logits.

PMA independently permutes query rows by $\Pi$ and paired K/V rows by
$\Sigma$, producing $\Pi\widehat Q$, $\Sigma\widehat K$, and
$\Sigma\widehat V$. Because the Server branch is unmasked, attention is
equivariant to these row permutations:
\begin{equation}
 \operatorname{Attn}
 (\Pi\widehat Q,\Sigma\widehat K,\Sigma\widehat V)
 =
 \Pi\operatorname{Attn}
 (\widehat Q,\widehat K,\widehat V).
\label{eq:row-permutation}
\end{equation}
Sharing $\Sigma$ between K and V preserves every key--value pair, while
$\Pi$ only reorders the output query rows. Feature transformations are fixed
for each layer and K/V head and reused across requests. For each request, PMA
samples a query-row permutation for every layer, query head, and prompt block,
and a shared K/V-row permutation for every layer, K/V head, and prompt block
or completed decode window. All request-specific permutations remain on the
Trusted Client.

\subsection{Exact Merge of Partial Softmax States}
\label{sec:partial-merge}

The Client and Server attend to disjoint K/V collections, but their normalized outputs cannot be added directly. Write $\operatorname{State}(Q;\mathcal A,M)=(\ell_{\mathcal A},U_{\mathcal A})$, where $\mathcal A$ contains paired K/V rows, $\ell_{\mathcal A}$ is the per-query log-sum-exp of scaled, masked Q/K scores and $U_{\mathcal A}$ is the normalized attention output over collection $\mathcal A$. We omit $M$ for an unmasked branch.

For two partial states $S_1=(\ell_1,U_1)$ and $S_2=(\ell_2,U_2)$ computed for
the same query rows over disjoint K/V collections, their exact row-wise merge
is
\begin{equation}
\begin{aligned}
 \ell
 &=
 \operatorname{logaddexp}(\ell_1,\ell_2),\\
 U
 &=
 e^{\ell_1-\ell}U_1
 +
 e^{\ell_2-\ell}U_2.
\end{aligned}
\label{eq:partial-state-merge}
\end{equation}
The exponential weights multiply each output row. We denote the result by $\operatorname{Merge}(S_1,S_2)$. In real arithmetic, the merged state is exactly the state obtained by
applying softmax over the union of the two K/V collections. It follows the same log-sum-exp principle used by online and
blockwise exact softmax computation
~\citep{milakov2018online,dao2022flashattention}. An empty branch has zero weight and uses $\ell=-\infty$, $U=0$; each causal query has at least one valid key.

The Server returns the log-normalizer and partial output for each query and head. The Client restores logical query order within each head, merges the two branches, and concatenates the head outputs for each token. It returns this feature-transformed output in logical token order to the Server for output projection.

\subsection{Prefill}
\label{sec:prefill}

Divide the prompt into contiguous logical blocks $\mathcal B_1,\ldots,\mathcal B_m$ of at most $B$ tokens. For queries in block $i$, the Client computes the causally masked state $S_i^{\mathrm C}$ over the current block, while the Server computes the unmasked state $\widetilde S_i^{\mathrm S}$ over all preceding blocks using queries $\Pi_i\widehat Q_i$. Prior K/V blocks retain their independent shared row permutations. The Client restores logical query order in both components of the Server state and computes
\begin{equation}
S_i=\operatorname{Merge}(S_i^{\mathrm C},\Pi_i^{-1}\widetilde S_i^{\mathrm S}).
\label{eq:prefill-merge}
\end{equation}
The two branches cover disjoint parts of the ordinary causal-attention domain. After block $i$, the Client appends $(\Sigma_i\widehat K_i,\Sigma_i\widehat V_i)$ to the Server cache using a fresh shared K/V permutation. The first block has no Server-side history; a shorter final block uses only its valid rows.

\subsection{Decode}
\label{sec:decode}
At step $t$, the Client adds the current K/V pair to its pending window $\mathcal P_t$, with $|\mathcal P_t|\le\tau$. The Server holds historical cache $\mathcal H_t$: prompt blocks and completed decode windows, each stored with its independent K/V-row permutation. Both branches use the current query $\widehat q_t$; a single query needs no row permutation. The Client merges
\begin{equation}
S_t=\operatorname{Merge}\big(
\operatorname{State}(\widehat q_t;\mathcal P_t),
\operatorname{State}(\widehat q_t;\mathcal H_t)\big).
\label{eq:decode-merge}
\end{equation}
After a step fills the pending window, the Client prepares a freshly permuted K/V block. It is uploaded and appended before historical attention in the next Server request, and the active pending window is cleared. If generation terminates, any unuploaded rows are discarded with the request state.

\subsection{Correctness and Trusted-Client Complexity}
\label{sec:correctness}

\paragraph{Correctness.}
Equations~\ref{eq:qk-compatibility}--\ref{eq:row-permutation} preserve attention under the compatible feature and row transformations. In each stage, the two branches partition the ordinary causal-attention domain; restoring query order and applying Equation~\ref{eq:partial-state-merge} therefore gives the ordinary attention output in real arithmetic after output projection. Appendix~\ref{sec:correctness-details} provides the derivation. Changed reduction order may introduce finite-precision deviations, evaluated in Section~\ref{sec:fidelity}.

\paragraph{Trusted-Client complexity.}
With prompt length $T$ and block size $B$, Client prefill attention costs $\mathcal O(TBd_h)$ per head, versus $\mathcal O(T^2d_h)$ for complete causal attention. Decode attends to at most $\tau$ pending rows, costing $\mathcal O(\tau d_h)$ per step independently of historical-cache length. Across both parties, total attention work remains $O(T^2d_h)$ in prefill and $O(nd_h)$ per decode step with $n$ available K/V rows, matching feature-based obfuscation: the two branches partition the same query--key pairs, and each query requires only an $O(d_h)$ merge. These are attention-only bounds; Section~\ref{sec:efficiency} evaluates system costs.

\subsection{Composition with Other Transformer Modules}
\label{sec:composition}
PMA focuses on attention because causal masking and incremental K/V-cache updates introduce order-dependent computations that make sequence-axis obfuscation particularly challenging. Many other Transformer operations, including per-token normalization and feed-forward networks, naturally preserve row permutations. Consequently, these operations can be performed on permuted representations while incorporating compatible feature-obfuscation schemes. Residual connections require consistent row permutations across both branches.

In a combined deployment, the Trusted Client maintains the correspondence between physical rows and logical token positions, while the Server processes obfuscated representations in permuted order. PMA handles the order-dependent attention computation within this framework.

We implemented this combination on Qwen1.5-MoE-A2.7B and evaluated the effect of sequence-axis obfuscation outside attention. Implementation details and experimental results are provided in Appendix~\ref{app:combined}.

\section{Evaluation}
\label{sec:evaluation}

We evaluate whether an attacker can recover prompt tokens from prefill attention representations or generated continuation tokens from completed K/V-cache windows. We also measure language-model quality, numerical accuracy, end-to-end latency, and communication cost.

Additional experiments in the appendix examine the composition of PMA with obfuscation in other modules, stronger reconstruction attacks, and sensitivity to block and window sizes. We also extend the evaluation to additional models, datasets, and longer generation sequences.

\subsection{Experimental Setup}
\label{sec:experimental-setup}

\paragraph{Models and implementation.}
We use Qwen1.5-MoE-A2.7B~\citep{qwen2024moe} throughout the main
evaluation. All methods run in BF16 with batch size one. PMA uses a prefill
block size of $B=16$ and a decode pending-window capacity of $\tau=16$. This checkpoint uses multi-head attention (MHA). We additionally report execution and latency results on Qwen2.5-32B~\citep{qwen2024qwen25}, which uses GQA.

\paragraph{Hardware and deployment.}
We use one NVIDIA RTX PRO 6000 Blackwell Server Edition GPU (96\,GB) and two Intel Xeon Platinum 8470Q CPUs. The intended same-host deployment places the Trusted Client in a CPU TEE and the Server on the GPU. We simulate the Client with an ordinary CPU process and measure Client computation together with CPU--GPU transfers. Deployment details are in Appendix~\ref{sec:experimental-configuration}.

\paragraph{Baselines.}
\textbf{Ordinary} is unmodified GPU inference.
\textbf{STIP-Attn}~\citep{yuan2026stip} folds feature permutations into the Server attention path; \textbf{AloePri-Attn}~\citep{lin2026aloepri} applies covariant obfuscation to that path. These attention-path adaptations retain logical sequence order and provide feature-obfuscation baselines for the attention protocol.
\textbf{PMA w/o causal partition} exposes current-block causal support while retaining PMA's feature and row transforms (prefill ablation).
\textbf{Trusted-Client Full Attention} keeps the entire K/V cache and computes causal attention on the CPU Client, with the remaining model on the GPU (efficiency baseline).

\paragraph{Datasets.}
Both reconstruction experiments use 30 source prompts from the WikiText-2 validation split~\citep{merity2017pointer}; calibration subsets are specified below. Perplexity uses the complete test split.

\subsection{Prefill Prompt Reconstruction}
\label{sec:prefill-reconstruction}

Inspired by Hidden No More~\citep{thomas2025hidden}, we reconstruct tokens from Server-visible layer-12 attention representations. Each of 30 prompts contains a 16-token known prefix and eight target tokens, totaling 240 targets. At each position, a fixed public Ordinary model proposes its top 256 tokens from the reconstructed prefix; the closest candidate extends that prefix. All settings share the proposal model, candidate budget, layer, and scoring rule.

The score averages a Q/K/V cosine distance with a distance between attention scores over known prefix positions (Appendix~\ref{sec:prefill-details}). The attack learns no method-specific inverse. Ordinary, STIP-Attn, and AloePri-Attn retain logical row order; PMA is scored at observed row indices without additional row assignment. Only the PMA w/o causal partition ablation uses causal-support counts to restore logical query and K/V order before scoring.

Following AloePri~\citep{lin2026aloepri}, we report Text Token Recovery Success Ratio (TTRSR): the percentage of target token IDs recovered at their logical positions. This measures ordered recovery, including row-assignment and accumulated prefix errors.

\begin{table}[!ht]
\centering
\caption{Prefill reconstruction at layer 12 over 240 target tokens.}
\label{tab:prefill-reconstruction}
\small
\begin{tabular}{@{}lr@{}}
\toprule
Setting & TTRSR (\%) $\downarrow$ \\
\midrule
Ordinary                 & 85.42 \\
STIP-Attn                & 58.75 \\
AloePri-Attn             & 26.67 \\
PMA w/o causal partition & 30.00 \\
\textbf{PMA}             & \textbf{0.00} \\
\bottomrule
\end{tabular}

\end{table}

\paragraph{Results.}
PMA reduces TTRSR to 0.00\% over the 240 target tokens, compared with 85.42\% for Ordinary and 26.67--58.75\% for the two feature-transformation baselines (Table~\ref{tab:prefill-reconstruction}). The public proposal model includes the target among its 256 candidates at 91.25\% of positions when given the correct prefix; the sequential attack uses its own reconstructed prefix.

Exposing the current-block causal support raises TTRSR from 0.00\% to
30.00\%. With the feature transformations and row permutations unchanged,
the support counts recover the logical query and K/V order before candidate
matching. The drop to 0.00\% under full PMA therefore shows that causal
partition removes the direct sequence-order signal used by this attack.
Comparisons with Ordinary, STIP-Attn, and AloePri-Attn additionally reflect
differences in their Server-visible feature coordinates.

\subsection{Decode Continuation Reconstruction}
\label{sec:decode-reconstruction}

\paragraph{Attack setup.}
We adapt the released Shadow in the Cache attack~\citep{luo2026shadow}, using six prompts for calibration and 24 for evaluation. Each evaluation prompt has a 16-token known prefix and a fixed 16-token Ordinary continuation (384 targets in total). For PMA, we construct the completed cache window offline from the fixed continuation's K/V states, applying the protocol's feature transforms and per-head row permutations before reconstruction. The attack uses upload row order without estimating head-specific permutations.

The attack uses 32 candidate tokens per position and beam width four. Candidate and observed K/V states are compared in a common feature basis, so this evaluation tests reconstruction after feature alignment. K/V matching distances are scaled using the six calibration prompts, with the scales then fixed for evaluation. We report layer 23, which gives the highest ROUGE-L F1 against PMA among layers 0, 12, and 23. Appendix~\ref{sec:decode-details} gives the scoring procedure and PMA feature-basis equivalence.

Following the released evaluator, we measure sentence-embedding cosine similarity~\citep{reimers2019sentencebert} and ROUGE-L F1~\citep{lin2004rouge}, capturing semantic similarity and word-sequence overlap.\footnote{The released evaluator calls sentence-embedding cosine similarity BERTScore; standard BERTScore instead compares token representations~\citep{zhang2020bertscore}.}

\begin{table}[!ht]
\centering
\caption{Decode reconstruction from layer 23 over 384 target tokens.}
\label{tab:decode-reconstruction}
\small
\begin{tabular}{@{}lrr@{}}
\toprule
Setting
& \shortstack{Sentence cosine\\similarity $\downarrow$}
& \shortstack{ROUGE-L\\F1 $\downarrow$} \\
\midrule
Ordinary
& 1.0000
& 1.0000 \\
STIP-Attn
& 1.0000
& 1.0000 \\
AloePri-Attn
& 0.9965
& 0.9813 \\
\textbf{PMA}
& \textbf{0.3997}
& \textbf{0.2419} \\
\bottomrule
\end{tabular}

\end{table}

\paragraph{Results.}
PMA reduces both semantic and word-sequence agreement: ROUGE-L F1 falls from 0.9813--1.0000 for the other settings to 0.2419, and sentence cosine similarity falls to 0.3997 (Table~\ref{tab:decode-reconstruction}). Because feature coordinates are aligned, this comparison shows the benefit of permuting completed windows under the evaluated K/V-matching procedure.

\subsection{Language Quality and Numerical Accuracy}
\label{sec:fidelity}

PMA maintains language-model quality close to Ordinary inference: its perplexity is 6.5148, compared with 6.5153 for Ordinary, and its full-vocabulary logit mean absolute error (MAE) is 0.0601 (Table~\ref{tab:language-quality}). Perplexity uses the complete WikiText-2 test split; logit MAE compares the methods on identical inputs at 256 uniformly spaced token positions. AloePri-Attn exhibits a larger logit deviation of 0.2534 in this setting. Quality is evaluated with PMA integrated into the model forward pass; latency is measured with separate CPU Client and GPU Server execution.

\begin{table}[!ht]
\centering
\caption{WikiText-2 test perplexity and full-vocabulary logit MAE relative
to Ordinary inference on the same inputs.}
\label{tab:language-quality}
\small
\begin{tabular}{@{}lrr@{}}
\toprule
Setting
& PPL $\downarrow$
& Logit MAE $\downarrow$ \\
\midrule
Ordinary
& 6.5153
& 0.0000 \\
STIP-Attn
& 6.5146
& 0.0530 \\
AloePri-Attn
& 6.6193
& 0.2534 \\
PMA
& 6.5148
& 0.0601 \\
\bottomrule
\end{tabular}

\end{table}

\subsection{End-to-End Efficiency}
\label{sec:efficiency}

We measure the same-host deployment described above. Each request contains
one prefill pass followed by 16 cached decode steps, replaying the same fixed reference token trajectory across methods. We evaluate prompt
lengths $T\in\{256,512,1024,2048\}$ in increasing and decreasing order.

At each length, we report medians over ten PMA and ten Trusted-Client Full Attention requests and twenty Ordinary requests, combining increasing/decreasing length sweeps. Warmup and timing details are in Appendix~\ref{sec:latency-details}.

\begin{table}[!ht]
\centering
\caption{Median same-host end-to-end request latency. Full denotes
Trusted-Client Full Attention. Each request contains one prefill pass and
16 cached decode steps.}
\label{tab:request-latency}
\small
\setlength{\tabcolsep}{3.2pt}
\begin{tabular*}{\columnwidth}
{@{\extracolsep{\fill}}rrrrrr@{}}
\toprule
$T$
& \shortstack{Ord.\\(ms)}
& \shortstack{PMA\\(ms)}
& \shortstack{PMA/\\Ord.}
& \shortstack{Full\\(ms)}
& \shortstack{Full/\\Ord.} \\
\midrule
256
& 553.592
& 1486.440
& 2.685$\times$
& 1758.830
& 3.177$\times$ \\
512
& 559.674
& 1481.687
& 2.647$\times$
& 1962.145
& 3.506$\times$ \\
1024
& 577.581
& 1591.153
& 2.755$\times$
& 2930.024
& 5.073$\times$ \\
2048
& 615.551
& 1767.318
& 2.871$\times$
& 6062.750
& 9.849$\times$ \\
\bottomrule
\end{tabular*}

\end{table}

\paragraph{End-to-end latency.}
PMA reduces request latency relative to Trusted-Client Full Attention at every tested prompt length. At $T=2048$, it takes 1767.318\,ms versus 6062.750\,ms, a 3.43$\times$ speedup (Table~\ref{tab:request-latency}). Across $T=256$--2048, the PMA-to-Ordinary ratio remains 2.647--2.871$\times$, whereas the Full Attention ratio grows from 3.177$\times$ to 9.849$\times$. This trend is consistent with the bounded Client attention work in Section~\ref{sec:correctness}: PMA keeps historical attention on the GPU and limits the Client to the current block or pending window.

\paragraph{Communication cost.}
The same-host measurements include local CPU--GPU data movement. We also
apply controlled delay to the same logical protocol messages using
1\,Gbps bandwidth and 1\,ms round-trip latency. Appendix~\ref{sec:latency-details} specifies the emulation setup.

At $T=2048$, the measured 16-step request transfers 1161.023\,MiB of core protocol tensors, excluding metadata and framing, and its median latency
increases from 1767.318\,ms in the same-host deployment to
12582.258\,ms. Under this condition, the emulated transfer delay accounts
for most of the request latency. The same-host deployment avoids this
external-link cost while retaining local CPU--GPU data movement.

A completed 16-token window adds 3\,MiB of core upload traffic across the 24 layers, giving an asymptotic core decode traffic of approximately 0.564\,MiB per cached token. Appendix~\ref{sec:upload-check} provides traffic accounting and upload verification.

\paragraph{Larger model with GQA.}
Table~\ref{tab:qwen32-main} reports the same-host execution results on Qwen2.5-32B (64 layers, 40 query heads, eight K/V heads). It uses BF16, $B=\tau=16$, and one prefill pass followed by 16 cached decode steps. On this larger GQA model, PMA has a 4.75--5.60$\times$ request-latency ratio relative to Ordinary. The stage breakdown is in Appendix~\ref{sec:qwen32-details}.
\begin{table}[t]
\centering
\caption{Qwen2.5-32B same-host request latency for one prefill pass and 16 cached decode steps.}
\label{tab:qwen32-main}
\begin{tabular}{rrrr}
\toprule
$T$ & Ordinary (ms) & PMA (ms) & PMA/Ordinary\\
\midrule
256 & 929.314 & 4409.579 & 4.745$\times$\\
512 & 960.601 & 5379.032 & 5.600$\times$\\
1024 & 1045.048 & 5443.676 & 5.209$\times$\\
2048 & 1246.847 & 6467.061 & 5.187$\times$\\
\bottomrule
\end{tabular}
\end{table}

\section{Conclusion}
\label{sec:conclusion}

PMA extends feature obfuscation to the sequence axis by partitioning attention between a Trusted Client and a Server. The Client handles causal blocks and pending decode windows, while the Server computes historical attention over permuted rows; exact state merging preserves ordinary attention in real arithmetic.

In the evaluated reconstruction attacks, PMA reduces prefill TTRSR to 0.00\% over 240 target tokens and decode ROUGE-L F1 to 0.2419, while maintaining language-model quality close to Ordinary inference. At $T=2048$, PMA achieves a 3.43$\times$ speedup over Trusted-Client Full Attention in the same-host 16-cached-step benchmark. Execution on Qwen2.5-32B further demonstrates compatibility with GQA. These results demonstrate the value of extending feature obfuscation with sequence protection and bounded Client attention work. Future work will strengthen protection against adaptive reconstruction from the remaining block/window structure and interaction transcript, while reducing communication cost.

\section*{Reproducibility Statement}
The supplementary code includes PMA, evaluation entry points, fixed configurations, prompt records, and compact results. The appendix provides derivations, implementation settings, and traffic accounting. The public package does not include the third-party STIP-Attn/AloePri-Attn implementations or the Qwen2.5-32B result directory. The model-level quality evaluation and separate CPU--GPU execution used for timing are described in Sections~\ref{sec:experimental-setup} and~\ref{sec:fidelity}.

\section*{AI Use Statement}
Generative AI tools assisted with literature search and synthesis, manuscript editing and formatting, code review and revision, experimental-methodology feedback, and interpretation of validation results. We reviewed all AI-assisted revisions and verified the reported experimental results against the implementation and experiment records. The authors are responsible for the final manuscript and supplementary materials.

\bibliographystyle{iclr2027_conference}
\bibliography{references}
\clearpage
\appendix

\section{Scope}

This supplement provides the derivations, experimental settings, and
additional measurements omitted from the main paper for space.
Unless stated otherwise, experiments use Qwen1.5-MoE-A2.7B in BF16 with
batch size one, prefill block size $B=16$, and decode window capacity
$\tau=16$.

\section{Correctness Details}
\label{sec:correctness-details}

\subsection{Feature transformations}

For one attention head, let $Q^{\rm R}$ and $K^{\rm R}$ denote the query and key
representations after RoPE.  With invertible
$G,H\in\mathbb{R}^{\headDim\times\headDim}$, PMA uses
\begin{align*}
 \widehat Q&=Q^{\rm R} G, &
 \widehat K&=K^{\rm R} G^{-\top},\\
 \widehat V&=VH, &
 \widehat W_O&=H^{-1}W_O .
\end{align*}
The query/key product is unchanged:
\[
 \widehat Q\widehat K^\top
 =Q^{\rm R} G(G^{-\top})^\top (K^{\rm R})^\top
 =Q^{\rm R}(K^{\rm R})^\top .
\]
The attention weights are therefore unchanged.  The transformed value basis
passes through the weighted sum and is removed by $\widehat W_O$:
\[
 \operatorname{Attn}(\widehat Q,\widehat K,\widehat V;M)
 \widehat W_O
 =
 \operatorname{Attn}(Q^{\rm R},K^{\rm R},V;M)W_O .
\]
Under grouped-query attention, query heads assigned to the same K/V head
share $G$ and $H$.  Each query head uses the corresponding row block of
$W_O$.

\subsection{Row permutations}

Let $\Pi$ permute query rows, and let $\Sigma$ permute paired K/V rows.  For
an unmasked attention branch,
\begin{align*}
 &\operatorname{softmax}_{\rm row}
 \left(\frac{\Pi Q(\Sigma K)^\top}{\sqrt{\headDim}}\right)\Sigma V\\
 &\qquad =
 \Pi\operatorname{softmax}_{\rm row}
 \left(\frac{QK^\top}{\sqrt{\headDim}}\right)V .
\end{align*}
The equality follows because right multiplication of the logits by
$\Sigma^\top$ only permutes entries within each softmax row, and multiplication
by $\Sigma V$ restores every key--value pair.  The remaining $\Pi$ only
permutes output rows.  The Client applies the inverse row mapping before the
partial states are merged.

\subsection{Exact merge}

For one fixed query $q$ and disjoint K/V index sets $\mathcal A_1,\mathcal A_2$, let $a_s=qk_s^\top/\sqrt{d_h}+M_s$ be the scaled, masked score and $v_s$ its paired value vector. For a nonempty set, define
\[
 Z_j=\sum_{s\in\mathcal A_j}\exp(a_s),\qquad \ell_j=\log Z_j,
\]
\[
 U_j=Z_j^{-1}\sum_{s\in\mathcal A_j}\exp(a_s)v_s .
\]
The normalization over their union is
\[
 \ell=\log(Z_1+Z_2)=\operatorname{logaddexp}(\ell_1,\ell_2).
\]
The corresponding output is
\[
\begin{split}
U
&=\frac{\sum_{s\in\mathcal A_1}\exp(a_s)v_s+
          \sum_{s\in\mathcal A_2}\exp(a_s)v_s}{Z_1+Z_2}\\
&=\exp(\ell_1-\ell)U_1+\exp(\ell_2-\ell)U_2 .
\end{split}
\]
Thus the merge used by PMA equals ordinary attention over
$\mathcal A_1\mathbin{\dot\cup}\mathcal A_2$ in real arithmetic.  Finite-precision evaluation and changed reduction order can introduce BF16 deviations.

\subsection{Causal-support counts}

For a causal block of $B$ valid tokens, the support matrix $C$ has row sums
$(1,\ldots,B)$ and column sums $(B,\ldots,1)$.  If the Server observes
$\widetilde C=\Pi C\Sigma^\top$, then
\[
 \widetilde C\mathbf 1=\Pi C\mathbf 1,\qquad
 \widetilde C^\top\mathbf 1=\Sigma C^\top\mathbf 1.
\]
All counts are distinct.  Sorting row counts in increasing order recovers the
logical query order; sorting column counts in decreasing order recovers the
logical K/V order.  This is the recovery procedure used only for the
\PMA{} without causal partition ablation.

\subsection{Trusted-Client attention work}

For prompt blocks $\mathcal B_i$ of size at most $B$,
\[
 \sum_i |\mathcal B_i|^2\headDim
 \leq B\sum_i|\mathcal B_i|\headDim
 =BT\headDim .
\]
The Client's prefill attention work is therefore
$O(TB\headDim)$, while complete causal attention is $O(T^2\headDim)$.
During decode, the Client attends to at most $\tau$ pending rows per step, so
its attention work is $O(\tau\headDim)$ independently of the historical-cache
length.  These bounds cover attention computation rather than data movement
or the remaining model.

\section{Experimental Configuration}
\label{sec:experimental-configuration}

\begin{table}[!ht]
\centering
\caption{Shared experimental settings.}
\label{tab:supp-shared-settings}
\begin{tabular}{ll}
\toprule
Item & Setting\\
\midrule
Primary model & Qwen1.5-MoE-A2.7B\\
Precision and batch & BF16, batch size 1\\
Prefill block size & $B=16$\\
Decode window & $\tau=16$\\
Reconstruction data & WikiText-2 validation\\
Perplexity data & Complete WikiText-2 test split\\
Timing lengths & $256,512,1024,2048$\\
Decode steps per timed request & 16 cached steps\\
\bottomrule
\end{tabular}
\end{table}

\paragraph{Data preparation.}
The 30 reconstruction groups come from the WikiText-2 validation split.
Both reconstruction experiments use these same source groups, from which
experiment-specific prefill and decode records are derived.  Prefill uses all
30 groups; decode uses six groups for calibration and 24 for evaluation.
The exact records, group identifiers, and preprocessing script are included
with the code.  Language quality uses all 299,078 tokenizer tokens in the
WikiText-2 test split, with context length 2048 and stride 512.

\paragraph{Hardware and software.}
The primary experiments use one NVIDIA RTX PRO 6000 Blackwell Server Edition
GPU with 96\,GB memory and two Intel Xeon Platinum 8470Q CPUs.  The process is
bound to 52 physical cores on one NUMA node, and the Trusted Client uses 40 CPU
threads.  The software environment uses Ubuntu 22.04.1 LTS, Python 3.10.20,
PyTorch 2.11.0+cu128 with CUDA runtime 12.8, and a repository-local
Transformers 5.13.0.dev0 source tree. The Trusted Client is simulated by an ordinary CPU process; hardware-TEE execution, protected-memory, and attestation costs are outside this measurement setup.

\paragraph{AloePri-Attn quality configuration.}
For language-quality evaluation, AloePri-Attn folds its Q/K feature transformations into the projection weights before RoPE, with no additional transformation after RoPE. This attention-scope adaptation differs from the literal Algorithm~2 construction in AloePri. Across all 24 layers,
the block parameters are $\beta=8$, $\gamma=1000$, and a maximum
window size of 8; the Q/K log-scale standard deviation is 0.35 and the minimum
absolute scale is 0.25. The V/O map uses a controlled spectrum with target condition
number 16. Embeddings, post-attention RMSNorm, FFN/MoE, final RMSNorm, and
the language-model head retain Ordinary computation.

\paragraph{Randomness.}
The performance input seed is 20260711, the quality-evaluation seed is
20260728, and the decode victim and permutation seeds are 20260726.
Prefill victim traces are generated once and then reused by every setting;
the trace artifacts record commitments for the request-specific PMA and
AloePri transformation seeds.  Each formal experiment uses the recorded
seed and saved victim trace.

\section{Prefill Reconstruction}
\label{sec:prefill-details}

\subsection{Scoring rule}

At target index $i$, the fixed public \Ord{} model proposes 256 candidate token IDs. For $X\in\{Q,K,V\}$, let $H_X$ be the number of heads, $X^{\rm pub}_{v,i,h}$ the representation of candidate token $v$ in head $h$, and $\widetilde X_{i,h}$ the observed representation supplied to the scorer. The candidate distance is
\begin{align*}
 d_X(v,i)
 &=\frac{1}{H_X}\sum_h
 \left[1-\cos\!\left(X^{\rm pub}_{v,i,h},
                         \widetilde X_{i,h}\right)\right],\\
 d_{\rm raw}&=\frac{d_Q+d_K+d_V}{3}.
\end{align*}
Here $\cos$ is cosine similarity and $\cosdist(x,y)=1-\cos(x,y)$. The raw-coordinate comparison uses the coordinates visible to the Server;
the attack does not learn an inverse feature transformation.

For the attention comparison, let
$A\in\mathbb{R}^{H_q\times16}$ contain the pre-softmax attention scores across $H_q$ query heads from
the current query row to the 16 known-prefix positions.  We compute
\begin{align*}
 \mu(A)&=\frac{1}{H_q}\mathbf 1^\top A,\\
 C(A)&=\frac{1}{H_q}
 (A-\mathbf 1\mu(A))^\top(A-\mathbf 1\mu(A)).
\end{align*}
The sequence score is
\begin{align*}
 d_{\rm seq}
 =\frac{1}{2}\big[&
 \cosdist\!\left(\mu(A^{\rm pub}),\mu(\widetilde A)\right)\\
 &+\cosdist\!\left(\vech(C(A^{\rm pub})),
                  \vech(C(\widetilde A))\right)\big],
\end{align*}
where $\vech$ contains the upper-triangular entries.  This descriptor is
invariant to one common permutation of the query heads but retains all
16 prefix coordinates and their cross-position covariance.  The final
distance is fixed for all settings:
\[
 d_{\rm total}=\frac{d_{\rm raw}+d_{\rm seq}}{2}.
\]
The lowest-distance candidate is appended to that setting's reconstructed
prefix, and the next position is then evaluated.

\subsection{Server-visible rows}

\begin{table}[!ht]
\centering
\caption{Rows used by the prefill reconstruction procedure.}
\label{tab:supp-prefill-views}
\small
\begin{tabular}{@{}p{0.40\linewidth}p{0.54\linewidth}@{}}
\toprule
Setting & Rows supplied to the scorer\\
\midrule
\Ord{}, \STIP{}, \Aloe{} & Logical sequence order\\
\PMA{} w/o causal partition & Degree-recovered logical order\\
\PMA{} & Physical order; no assignment or causal support\\
\bottomrule
\end{tabular}
\end{table}

All settings use the same public proposal model, candidate budget, layer 12,
initial prefix, and distance.  The public proposal contains the target at
91.25\% of positions when conditioned on the true preceding tokens.  The
main result uses sequential reconstruction, for which earlier predictions
determine later candidate sets.  TTRSR is the fraction of the 240 target
positions whose reconstructed token ID equals the reference token ID at the
same logical position.

\section{Decode Reconstruction}
\label{sec:decode-details}

The decode experiment follows the released KV-cache reconstruction procedure
used in the main paper.  The six calibration groups and 24 evaluation groups
are disjoint.  Each evaluation example contains a 16-token known prefix and a
fixed 16-token continuation generated by \Ord{} inference.  The target
generator uses temperature 0.8 and a top-32 set; the same frozen
continuations are used by every setting.  The evaluation materializes the completed 16-token window offline; in the live protocol, this window is uploaded in the next Server request. Reconstruction is scored on those 16 target tokens, giving 384 evaluation tokens.

The reconstruction procedure uses 32 attack candidates, beam width 4,
calibration candidate budget 64, assumed target rank 8, language-model weight
0.001, and threshold margin 0.01.  Calibration estimates separate K and V distance scales from the six calibration groups. For each candidate, the scorer computes the Frobenius distances to the observed K/V row, divides each distance by its calibrated scale, and sums the two values. Thus normalization acts on matching distances rather than on the K/V vectors.

The evaluation assumes matched feature coordinates for candidate and observed states. For PMA, scoring is performed in the Ordinary feature basis: applying the same signed feature permutation to both tensors preserves their Frobenius distance. This change of basis leaves the independently permuted row order used by the PMA reconstruction test unchanged.

For \Ord{}, \STIP{}, and \Aloe{}, the K/V rows are processed in generation
order.  For \PMA{}, the attack receives each completed window in its
Server-visible upload order and does not estimate the independent row
permutations used by different K/V heads.  The 16-row PMA window is
materialized offline with the same feature transformations and per-head
row permutations as the protocol.  This artifact corresponds to the completed window that would be appended in the next Server request; it is not a termination-time capture of Client-only pending rows.

We evaluate layers 0, 12, and 23.  Table~\ref{tab:supp-decode-layers} reports
ROUGE-L F1 for every layer.  Layer 23 gives the highest score against PMA
and is therefore used in the main paper together with sentence-embedding
cosine similarity.

\begin{table}[!ht]
\centering
\caption{Decode ROUGE-L F1 across attack layers.}
\label{tab:supp-decode-layers}
\begin{tabular}{lrrr}
\toprule
Setting & Layer 0 & Layer 12 & Layer 23\\
\midrule
\Ord{} & 1.0000 & 1.0000 & 1.0000\\
\STIP{} & 1.0000 & 1.0000 & 1.0000\\
\Aloe{} & 0.9764 & 0.9766 & 0.9813\\
\PMA{} & 0.0911 & 0.2116 & 0.2419\\
\bottomrule
\end{tabular}
\end{table}

The sentence score in the main paper is the cosine similarity between
mean-pooled, L2-normalized all-mpnet-base-v2 sentence embeddings.
ROUGE-L is word-level longest-common-subsequence F1.  These definitions match
the released evaluator used by the decode attack; the former is not the
token-matching definition of standard BERTScore.

\section{Latency and Communication}
\label{sec:latency-details}

\subsection{Qwen1.5-MoE-A2.7B}

Each timed request consists of one prefill pass followed by 16 cached decode
steps using fixed reference token trajectories. These runs stop before the first completed-window upload at cached step 17. Table~\ref{tab:supp-qwen15-components} gives the prefill and decode
components of the main-paper request totals.  Prefill values are milliseconds
per request, and decode values are milliseconds per cached token. Request, prefill, and per-token decode medians are aggregated separately, so their displayed values need not add up exactly.

\begin{table}[!ht]
\centering
\caption{Same-host latency breakdown for Qwen1.5-MoE-A2.7B.}
\label{tab:supp-qwen15-components}
\begin{tabular}{rrrrr}
\toprule
$T$ & Ord. prefill & PMA prefill & Ord. decode & PMA decode\\
\midrule
256  & 61.142 & 153.397 & 30.753 & 83.112\\
512  & 65.290 & 193.756 & 30.906 & 80.472\\
1024 & 79.593 & 286.461 & 31.037 & 81.381\\
2048 & 117.796 & 458.312 & 31.096 & 80.991\\
\bottomrule
\end{tabular}
\end{table}

Lengths are run in increasing and decreasing order.  In each direction, PMA
uses two warmup requests followed by five measured requests.  Ordinary is
measured for five requests before and five requests after the protected paths,
with no second warmup phase.  The reported medians therefore use 10 PMA and
20 Ordinary measurements per length.  Model loading, offline provisioning,
and one-time initialization are excluded.

For the controlled 1\,Gbps, 1\,ms round-trip condition, the logical protocol
traffic and resulting PMA request latency are shown in
Table~\ref{tab:supp-network}.  This experiment adds bandwidth serialization
and propagation delay to the same messages while retaining the measured
same-host computation and staging path.

\begin{table}[!ht]
\centering
\caption{Controlled 1\,Gbps communication experiment.}
\label{tab:supp-network}
\begin{tabular}{rrrr}
\toprule
$T$ & Traffic (MiB) & Request (ms) & Same-host (ms)\\
\midrule
256  & 150.398  & 3792.983  & 1486.440\\
512  & 294.773  & 5088.339  & 1481.687\\
1024 & 583.523  & 7612.960  & 1591.153\\
2048 & 1161.023 & 12582.258 & 1767.318\\
\bottomrule
\end{tabular}
\end{table}

The delay experiment does not model socket processing,
packetization, congestion control, external-process scheduling, protected
memory, attestation, or other TEE-specific costs.

\subsection{Qwen2.5-32B execution}
\label{sec:qwen32-details}

We also run the PMA execution path on Qwen2.5-32B in BF16.  The model has
64 layers, hidden size 5120, 40 query heads, and eight K/V heads.  The
protocol remains $B=\tau=16$, and each request again contains one prefill pass
and 16 cached decode steps.  Table~\ref{tab:supp-qwen32} reports the
same-host request latency and its prefill and decode components.

\begin{table}[!ht]
\centering
\caption{Same-host latency for Qwen2.5-32B. Request and prefill values are
ms/request; decode values are ms/token.}
\label{tab:supp-qwen32}
\begin{tabular}{llrrr}
\toprule
Stage & $T$ & Ordinary & PMA & Ratio\\
\midrule
\multirow{4}{*}{Request}
 & 256  & 929.314  & 4409.579 & 4.745$\times$\\
 & 512  & 960.601  & 5379.032 & 5.600$\times$\\
 & 1024 & 1045.048 & 5443.676 & 5.209$\times$\\
 & 2048 & 1246.847 & 6467.061 & 5.187$\times$\\
\midrule
\multirow{4}{*}{Prefill}
 & 256  & 88.093  & 536.088  & 6.085$\times$\\
 & 512  & 118.520 & 969.163  & 8.177$\times$\\
 & 1024 & 200.303 & 1387.956 & 6.929$\times$\\
 & 2048 & 395.590 & 2476.315 & 6.260$\times$\\
\midrule
\multirow{4}{*}{Decode}
 & 256  & 52.540 & 239.596 & 4.560$\times$\\
 & 512  & 52.595 & 276.706 & 5.261$\times$\\
 & 1024 & 52.764 & 246.445 & 4.671$\times$\\
 & 2048 & 53.199 & 251.889 & 4.735$\times$\\
\bottomrule
\end{tabular}
\end{table}

The execution evaluation covers both Qwen1.5-MoE-A2.7B and Qwen2.5-32B; reconstruction is evaluated on Qwen1.5-MoE-A2.7B.

\section{Reproduction Files}

The code/data supplement contains the PMA implementation, the exact prompt
records, preprocessing code, fixed PMA configurations, PMA attack and
evaluation entry points, and compact machine-readable summaries for the
released Qwen1.5-MoE experiments.  Model weights are not included. The package includes the WikiText-2 test text and metadata used by the evaluation; the README gives the public model and dataset
identifiers, expected hashes for derived records, and foreground commands.
Third-party STIP-Attn and AloePri-Attn implementations and the Qwen2.5-32B
result directory are not included in the public package.

\section{Decode-Window Upload Verification}
\label{sec:upload-check}
A separate functional run on an NVIDIA A100 40\,GB used Qwen1.5-MoE-A2.7B in BF16, $T=256$, and $B=\tau=16$. One prefill pass and 17 cached decode steps completed. All 24 layers uploaded and acknowledged one 16-token K/V window at cached step 17; the Server cache contained 272 tokens and the Client retained one active token after releasing the prepared window. The core upload payload was 3,145,728 bytes and total decode core traffic was 9,856,512 bytes. This functional run verifies the first periodic upload and cache lifecycle; the formal latency measurements use the Blackwell setup in Section~\ref{sec:efficiency}.

For $D\geq1$ cached decode steps, the current MHA configuration transfers
\[
 \mathrm{Bytes}_{\rm decode}(D)
 =D\,L(4dw+4n_h)
 +\left\lfloor\frac{D-1}{\tau}\right\rfloor L(2\tau dw),
\]
where $L=24$ is the layer count, $d=2048$ the total head width, $n_h=16$ the head count, and $w=2$ bytes for BF16; log-normalizers use four bytes. These are core protocol tensors only, excluding metadata and framing. The second term accounts for completed-window uploads; it is zero at $D=16$ and first becomes nonzero at $D=17$.

\clearpage
\section{Obfuscation beyond attention}\label{app:combined}

\paragraph{Preserving row order across modules.}
A token-wise operation $f$ with shared parameters satisfies $f(PX)=P f(X)$ for a row permutation $P$ and a matrix of token representations $X$. For a residual addition, both branches must use the same permutation so that $PX+PY=P(X+Y)$. In our implementation the Client tracks the mapping to logical positions and handles positional encoding at the attention boundary. The Server processes the permuted rows through token-wise normalization, feed-forward layers and per-token expert computation. The final normalization and language-model head retain the physical row order. This argument concerns the ordering of rows. Compatibility of feature transformations with the individual operations requires a separate construction.

\paragraph{Combined implementation.}
On Qwen1.5-MoE-A2.7B, we paired PMA with an expanded feature transformation inspired by AloePri~\citep{lin2026aloepri}, vocabulary-row obfuscation and fixed perturbations of embedding and output weights. The Server uses transformed weights, with the output transformation folded into the projection offline. The Client retains the feature maps and vocabulary mapping. This experiment extends the attention-only prototype described in Section~\ref{sec:method}.

\paragraph{What can be inferred from the Server transcript?}
We held PMA and the other transformations fixed and toggled only sequence-axis obfuscation outside attention. Without that permutation, associations between the ordered prefix and input aliases accounted for all 39 recovered positions. Applying the permutation reduced recovery to one position (Table~\ref{tab:outside}). The comparison measures this particular prefill association channel. Block and window order remain observable, and the experiment does not establish confidentiality of the entire transcript.

\begin{table}[ht]
\centering
\caption{Prefill association recovery from the Server transcript. Both settings use PMA.}
\label{tab:outside}
\begin{tabular}{@{}lrr@{}}\toprule
Protection outside attention & Recovered positions & TTRSR \\\midrule
Feature only & 39/240 & 16.2500\%\\
Feature and sequence & 1/240 & 0.4167\%\\\bottomrule
\end{tabular}
\end{table}

\section{Additional reconstruction evaluations}\label{app:additional}
\paragraph{Row assignment and language-model reordering.}
We kept the targets fixed across four variants. The original procedure (O) and the assignment variant (A) differ in whether the search jointly considers tokens and their physical rows, with a common assignment across heads in decode. Given the block boundaries and public prefix, the language model (LM) reorders each recovered multiset with beam width four, preserving multiplicities. Table~\ref{tab:extraatt} shows that assignment improved decode reconstruction. Reordering did not improve either starting point on these targets. In particular, reordering cannot recover tokens missing from the multiset.

\begin{table}[ht]
\centering
\caption{PMA reconstruction on supplementary targets. Decode scores use word-level ROUGE-L F1.}
\label{tab:extraatt}
\begin{tabular}{@{}lrrrr@{}}\toprule
Metric & O & A & O+LM & A+LM\\\midrule
Prefill TTRSR (\%) & 0.0000 & 0.4167 & 0.0000 & 0.0000\\
Decode F1 & 0.175364 & 0.223618 & 0.164826 & 0.203335\\\bottomrule
\end{tabular}
\end{table}

\paragraph{Online cache.}
On the supplementary decode targets, the word-level ROUGE-L F1 scores were 0.994048 for Ordinary, 0.997024 for KV-Cloak~\citep{luo2026shadow} using its Server-visible fused BF16 online cache, and 0.175364 for PMA. This online-cache evaluation is separate from the attention-path comparison in Table~\ref{tab:decode-reconstruction}, where PMA scored 0.2419.

\paragraph{Model and dataset coverage.}
Table~\ref{tab:coverage} reports the original reconstruction procedures on additional models and inputs. Qwen3-8B-Base uses grouped-query attention and learned query/key normalization. Its decode evaluation aligns candidate and observed feature coordinates as in the main controlled comparison. We also tested PMA on CNN/DailyMail news inputs with Qwen1.5-MoE-A2.7B.

\begin{table}[ht]
\centering
\caption{Additional models and news inputs. F1 denotes word-level decode ROUGE-L F1.}
\label{tab:coverage}
\begin{tabular}{@{}llrr@{}}\toprule
Model and input & Method & Prefill TTRSR (\%) & Decode F1\\\midrule
Qwen2.5-32B & Ordinary & 80.8333 & 1.000000\\
 & PMA & 0.0000 & 0.219289\\
Qwen3-8B-Base & Ordinary & 79.1667 & 0.993007\\
 & PMA & 1.2500 & 0.237665\\
Qwen1.5-MoE-A2.7B (news) & PMA & 0.4167 & 0.184296\\\bottomrule
\end{tabular}
\end{table}

\section{Parameter sensitivity and sustained generation}
\paragraph{Measurement conditions.}
For all timings in this section we used two AMD EPYC 7542 CPUs and one NVIDIA A100 80\,GB PCIe GPU with Qwen1.5-MoE-A2.7B, BF16 and SDPA. We report median end-to-end request latency on two inputs, replaying the same reference trajectory across methods for each input. The CPU process simulates the Trusted Client. These measurements do not include hardware isolation overhead. Remote use also depends on link bandwidth and round-trip time.

\paragraph{Block size and window capacity.}
We varied one parameter at a time and fixed the other at 16. Larger blocks increase local prefill work. At $T=2048$ and $D=16$, batched transfers kept the core traffic at 1161.023\,MiB and the number of interaction rounds unchanged across the tested block sizes. Larger windows require more pending storage but reduce upload frequency. For $D=256$, capacities 4, 16 and 64 give 63, 15 and 3 uploads per layer, with protocol-derived decode traffic of 143.625, 141.375 and 132.375\,MiB. The first uploaded window defines the decode target, so its length changes with $\tau$. Table~\ref{tab:sweepmore} illustrates the trade-off behind our default of 16 without establishing a universal optimum.

\begin{table}[ht]
\centering
\caption{Separate sweeps of $B$ and $\tau$. PMA request times are in ms for inputs 1 and 2. Prefill timing uses $(T,D)=(2048,16)$ and decode timing uses $(256,256)$.}
\label{tab:sweepmore}
\small
\begin{tabular}{@{}rrrr@{\qquad}rrrr@{}}\toprule
$B$ & TTRSR (\%) & Input 1 & Input 2 & $\tau$ & F1 & Input 1 & Input 2\\\midrule
4 & 0.4167 & 4098.267 & 4164.422 & 4 & 0.397817 & 33384.409 & 33274.437\\
8 & 0.0000 & 4101.795 & 4150.238 & 8 & 0.260292 & 36838.915 & 36701.283\\
16 & 0.0000 & 3997.870 & 4016.536 & 16 & 0.175364 & 34311.053 & 34540.347\\
32 & 0.8333 & 4076.282 & 4072.914 & 32 & 0.184303 & 34039.041 & 33976.423\\
64 & 0.0000 & 4173.802 & 4108.769 & 64 & 0.177655 & 33592.356 & 33410.617\\\bottomrule
\end{tabular}
\end{table}

\clearpage
\subsection{End-to-end latency across generation lengths}
\paragraph{Longer requests and comparison scope.}
Tables~\ref{tab:longer} and~\ref{tab:intermediate} include repeated uploads. STIP-Attn and AloePri-Attn cover the attention path, and KV-Cloak uses its online cache. All three have lower latency than PMA in these measurements. The speed advantage of PMA is relative to Trusted-Client Full Attention (Full), which computes all historical attention on the Client. At $D=256$, the Full-to-PMA latency ratio grows from about $1.16\times$ at $T=256$ to $2.34$--$2.39\times$ at $T=2048$. At $T=2048$, the PMA-to-Ordinary ratio falls from about $4.8\times$ at 16 steps to $3.2\times$ at 128 steps and $3.0\times$ at 256 steps as the initial prefill cost is spread over more decode steps.

\begin{table}[ht]
\centering
\caption{Median request latency in ms on two inputs. Ord. denotes Ordinary, STIP and AloePri denote their attention-path adaptations, and KV denotes KV-Cloak.}
\label{tab:longer}
\small
\setlength{\tabcolsep}{3pt}
\begin{tabular}{@{}rrrrrrrrr@{}}\toprule
Input & $T$ & $D$ & Ord. & PMA & Full & STIP & AloePri & KV\\\midrule
1 & 256 & 16 & 798.260 & 2746.729 & 6826.208 & 831.500 & 804.930 & 893.680\\
1 & 2048 & 16 & 835.085 & 3997.870 & 20895.435 & 880.117 & 848.016 & 1070.736\\
1 & 256 & 256 & 11651.132 & 34311.053 & 39953.739 & 12162.660 & 11684.822 & 11660.823\\
1 & 2048 & 256 & 11692.382 & 35600.043 & 83212.754 & 12131.320 & 11786.806 & 11808.687\\
\midrule
2 & 256 & 16 & 800.854 & 2775.423 & 6901.368 & 834.322 & 806.357 & 882.919\\
2 & 2048 & 16 & 837.463 & 4016.536 & 21321.503 & 876.317 & 849.332 & 1064.096\\
2 & 256 & 256 & 11718.998 & 34540.347 & 40149.621 & 12107.292 & 11722.317 & 11575.417\\
2 & 2048 & 256 & 11774.015 & 35783.563 & 85613.483 & 12206.747 & 11675.957 & 11930.252\\
\bottomrule
\end{tabular}
\end{table}

\begin{table}[ht]
\centering
\caption{Intermediate generation length ($D=128$). The ratios compare latencies within each row.}
\small
\begin{tabular}{@{}rrrrrrr@{}}\toprule
Input & $T$ & Ord. (ms) & PMA (ms) & Full (ms) & PMA/Ord. & Full/Ord.\\\midrule
1 & 256 & 5881.085 & 17508.164 & 21752.433 & 2.9770 & 3.6987\\
1 & 2048 & 5922.031 & 18887.320 & 49426.874 & 3.1893 & 8.3463\\
2 & 256 & 5888.950 & 17766.455 & 21654.320 & 3.0169 & 3.6771\\
2 & 2048 & 5895.454 & 18902.131 & 50312.760 & 3.2062 & 8.5342\\\bottomrule
\end{tabular}
\label{tab:intermediate}
\end{table}

\paragraph{Client resources.}
Restricting the Client to eight physical CPU cores raised PMA latency to 3317.508\,ms at $T=256$ and 5969.388\,ms at $T=2048$, both with $D=16$. Full took 8593.575 and 36867.720\,ms, respectively. The test isolates a core-count constraint on a server CPU. Devices with limited memory or compute and deployments with high network latency may incur substantially different costs.

\end{document}